\documentclass[fleqn]{2023SCGE}
\begin{document}

\ensubject{subject}

\ArticleType{Article}
\SpecialTopic{SPECIAL TOPIC: Astrophysics}
\Year{2026}
\Month{June}
\Vol{66}
\No{1}
\DOI{??}
\ArtNo{000000}
\ReceiveDate{June 11, 2026}
\AcceptDate{July 6, 2026}

\title{Investigating the vertical distribution of the disk as a function of radial action: Insight results from TNG50 MW/M31 sample}{Investigating the vertical distribution of the disk as a function of radial action: Insight results from TNG50 MW/M31 sample}

\author[1]{Yunpeng Jia}{{jiayunpeng11@mails.ucas.ac.cn}}%
\author[2]{Yingjie Jing}{}
\author[3]{Cuihua Du}{}
\author[2,3]{Yuqin Chen}{}%
\author[4]{Chengqun Yang}{}
\author[2,3]{Gang Zhao}{}

\AuthorMark{Jia Yunpeng}

\AuthorCitation{Jia et al.}

\address[1]{School of Physics and Electronic Engineering, Shangqiu Normal University, Shangqiu, 476000, P. R. China;}
\address[2]{National Astronomical Observatories, Chinese Academy of Sciences, Beijing, 100101, P. R. China;}
\address[3]{School of Astronomy and Space Science, University of Chinese Academy of Sciences, Beijing 100049, P. R. China;}
\address[4]{School of Physics and Optoelectronic Engineering, Hainan University, Haikou, 570228, P. R. China}

\abstract{Based on previous findings of a monotonic correlation between radial action and scale-height in the Galactic disks, we reveal that this relationship extends to other Milky Way-like galaxies, as confirmed by analysis of 60 arbitrarily selected Milky Way-like galaxies drawn from the TNG50 MW/M31-like catalog. As a first attempt to investigate the effect of a major merger on the relationship between radial action and scale-height, 
we conduct a detailed case study of a galaxy from the MW/M31 sample that underwent a major merger and subsequently evolved in a merger-free environment. By comparing the relationship between radial action and scale-height for different stellar populations in this galaxy, we find that for the youngest population no monotonic increase of scale-height with radial action is present before the major merger began, whereas such an increase emerges after the major merger concluded. For both a population formed before the major merger began and the oldest stellar population, we find that no monotonic increase of scale-height with radial action is present either before or after the major merger. These results reveal an empirical difference among stellar populations formed at different epochs, and are consistent with, but do not uniquely require, a scenario in which merger-induced star formation produces a monotonic increase of scale-height with radial action.
In addition, we find that an age group of star particles formed 2.5-3.5 Gyr after the major merger concluded shows a close match to the Galactic thick disk. This work highlights a promising new avenue to observationally constrain the formation and evolutionary history of the Galactic thick disk.
}



\maketitle


\begin{multicols}{2}
\section{Introduction}
The vertical structure of Galactic disks, commonly quantified by the scale-height of exponential\cite{Gilmore1983,Du2006,Juric2008,Jia2014,Mackereth2017} or isothermal\cite{Spitzer1942,Xiang2018,Vieira2023} disk models, serves as a crucial fossil record of their assembly and dynamical evolution. 
This structure is shaped by a complex interplay of internal processes and external perturbations, 
such as star formation\cite{Brook2004,Bournaud2009,Grand2016} and secular heating from giant molecular clouds\cite{Spitzer1953,Lacey1984,Hanninen2002}, bars\cite{Saha2010,Grand2016}, or transient spiral arms\cite{Barbanis1967,Lynden-Bell1972,Carlberg1985}, and external perturbations, 
most notably galaxy interactions\cite{Toth1992,Abadi2003} and mergers\cite{Quinn1993,House2011}.
Disentangling these contributions is fundamental to interpreting the present-day structure of disk galaxies, 
including the origin of the Milky Way's (MW's) distinct thin and thick disk components. 
A key to distinguishing these pathways lies in identifying observables that can separately trace the roles of dynamical heating and in-situ star formation in setting the vertical stellar distribution.

Traditionally, the study of disk heating has relied on analyzing the relationship between stellar velocity dispersions and ages within stellar populations, 
a method limited by the challenges inherent in measuring precise stellar ages\cite{Soderblom2010}. 
Recent advances in galactic dynamics highlight the power of action-space coordinates, particularly the radial action, 
for dissecting a galaxy's dynamical history\cite{Ting2019,Jia2023,Jia2024,Palicio2025}. As an adiabatic invariant, radial action is
 conserved under slow changes of the gravitational potential and serves as an excellent proxy for the degree of radial heating a stellar population has experienced.
Observational work by Jia et al. (2023, hereafter shorted as J23)\cite{Jia2023} has demonstrated that the scale-height in the Galactic disk exhibits a tight correlation with radial action, a correlation that encodes the formation and heating history driven by various dynamical processes.
Complementary N-body simulations by Jia et al. (2024, hereafter shorted as J24)\cite{Jia2024} further showed that this correlation for the Galactic thin disk can be reproduced by a simple model of a disk within a static halo potential, while that of the thick disk requires additional heating sources. This establishes the relationship between radial action and scale-height as a practical tool for studying disk formation and heating processes.

There are evidences that the MW experienced several major merger events, for example,  
the ancient Gaia-Sausage-Enceladus dwarf galaxies\cite{Belokurov2018,Myeong2018,Helmi18,Haywood2018,Zhao21}.
Investigating how major mergers contributed to star formation and dynamical heating of the pre-existing disk, and how these processes collectively shape the
relationship between radial action and scale-height, is therefore crucial for understanding disk formation and evolution.
Such an investigation also provides a direct test of the diagnostic power of the radial action versus scale-height relation
in probing disk formation and dynamical heating history.
Cosmological hydrodynamical simulations like TNG50 simulation\cite{Pillepich2019,Nelson2019} provide an ideal testbed for exploring this topic.

In this study, we leverage the TNG50 simulation to conduct a detailed investigation of vertical scale-height of the disk as a function of radial action, using a sample arbitrarily selected from the TNG50 MW/M31-like galaxy analogs\cite{Pillepich2024}. 
We perform a focused case study on a galaxy with subhalo ID of 555601, which experienced a major merger and has remained merger-free ever since.
This enables us to track the evolution of the relationship between radial action and scale-height across cosmic time, 
and the present work represents an attempt to answer a key question: can this relationship serve as an observable that separately traces the roles of dynamical heating and in-situ star formation in setting the vertical stellar distribution?

This paper is structured as follows. In Section 2, we briefly describe the MW/M31-like galaxy analogs. The results and discussion are presented
in Section 3. Finally, a summary and conclusions are given in Section 4.

\section{The brief description on TNG50 MW/M31-like sample}
TNG50\cite{Pillepich2019,Nelson2019} is a state-of-the-art cosmological magnetohydrodynamical  simulation within the IllustrisTNG project\cite{Nelson2018,Naiman2018,Pillepich2018,Marinacci2018,Springel2018}.
TNG50 evolves cold dark matter, gas, stars, supermassive black holes, and magnetic fields, with a resolution of $8.5\times 10^{4}$ $\mathrm{M}_\odot$ for baryons and 
$4.5 \times 10^{5}$ $\mathrm{M}_\odot$ for dark matter.
Galaxies and dark matter haloes were identified using the SUBFIND algorithm \cite{Springel2001} and linked between snapshots by the
SUBLINK merger tree code \cite{Rodriguez-Gomez2015}.

In this work, we use the publicly available MW/M31-like analogues catalog in TNG50\cite{Pillepich2024}, which contains 198 MW/M31-like galaxies.
The detailed selection criteria for MW/M31-like galaxies can be found in \cite{Sotillo-Ramos2022} or \cite{Pillepich2024}.
We arbitrarily chose 60 galaxies to study the relationship between radial action and scale-height of stellar particles at the $z=0$. 
The stellar masses of these 60 galaxies, measured within a 3D aperture of radius 30~kpc, cover nearly uniformly the stellar mass range of the entire catalog($0.3$--$1.6 \times 10^{11}~\mathrm{M}_\odot$), albeit with a modest overrepresentation of galaxies around $1.0 \times 10^{11}~\mathrm{M}_\odot$.

In this work, we exclude the wind particles from ``PartType4'',
where it stands for stars and wind particles, of all the snapshots.
The spatial positions and velocities of particles in a TNG50 galaxy are taken from the \emph{RotatedCoordinates} and \emph{RotatedVelocities}, respectively. To isolate disk star particles, we employ the \emph{JEHistogram} decomposition method implemented in the GalaxyChop package \cite{Cristiani2024}. This method improves upon the classical approach of Abadi et al. \cite{Abadi2003} by incorporating the energy distribution in addition to the circularity parameter, where the circularity is defined as the ratio $J_z(E)/J_{\rm circ}(E)$ (i.e., the $z$-component of the angular momentum divided by the circular angular momentum for a given energy $E$). 
The gravitational potential is constructed from the mass distributions of dark matter, stars, and gas using the AGAMA package \cite{Vasiliev2019AGAMA}, assuming an axisymmetric potential. Star particles that are not gravitationally bound, i.e., those with total energy (the sum of potential and kinetic energy) greater than or equal to zero, are excluded during the disk isolation procedure. 

Once disk stars are selected, the actions of stellar particles are computed using the St\"ackel fudge method implemented in AGAMA \cite{Vasiliev2019AGAMA}. This approximate approach assumes that motion in an axisymmetric potential is locally well described by a separable St\"ackel form, evaluating actions by substituting the true potential into expressions derived for St\"ackel potentials (without explicitly constructing an approximating St\"ackel potential). For typical disk-star orbits in realistic Galactic potentials, the root-mean-square variation of the radial action along numerically integrated orbits is at the level of a few percent or better, with larger deviations occurring for resonant or highly eccentric orbits. Under the epicycle approximation, the radial action of a typical disk star on a near-circular orbit is proportional to the orbital eccentricity. Since the accuracy of the St\"ackel fudge degrades for highly eccentric orbits, we restrict our analysis to stars with radial action $J_R < 300$~kpc~km~s$^{-1}$ (and in some cases even lower), corresponding to eccentricities below 0.5 for a typical Galactic disk star near the Sun (see Figure~2 of J23).
Additionally, to obtain a cleaner sample of disk stars, we exclude the innermost region of the galaxy
($\sqrt{x^2+y^2} \leq 3.5$ kpc, where $x$ and $y$ are the Cartesian coordinates of the star particles)
in this work, because distinguishing disk stars from spheroidal stars is more difficult in the central region
\cite{Cristiani2024}.

To derive the relationship between radial action and scale-height for disk stars, we adopt the same method for estimating the scale-height of the stellar disk as that used in J23 and J24 \cite{Jia2023,Jia2024}. Specifically, the vertical number density distribution of disk stars is modeled as an exponential profile, and the scale-height is obtained by fitting this profile
by the maximum likelihood technique\cite{Bienayme1987}. The fits are performed over the region $|z| < 10$ kpc, where $z$ is the Cartesian coordinate of the star particles, using a bin size of 0.1 kpc. We require at least 10 particles per bin for the bin to be included in the fit.
The uncertainties on the scale-heights are estimated using a Monte Carlo approach. We perform 500 Monte Carlo realizations by drawing mock data from the best-fitting model with independent Poisson noise, and refit the model to each realization. 
The standard deviation of the best-fitting scale-heights from these realizations 
defines the uncertainty. This uncertainty is systematically larger in bins at large radial action than in those at small radial action. In most cases the relative uncertainty is below 1\%, and even in the worst case it does not exceed 10\%.

\begin{figure*}
	\includegraphics[width=0.9\hsize]{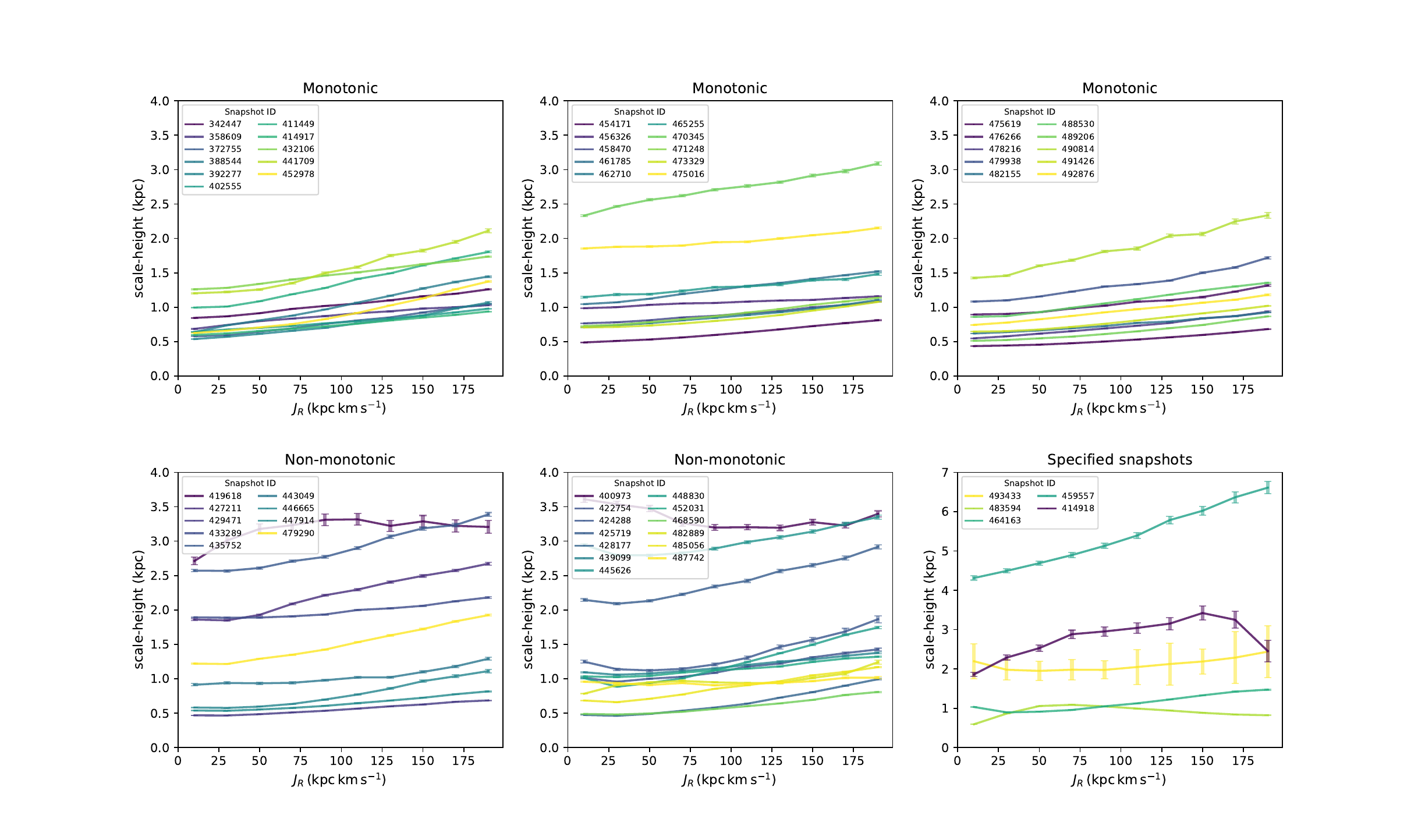}
	\caption{Relationship between radial action and scale-height for stellar particles in the MW/M31-like galaxies catalog. The subfindIDs of galaxies are listed in the legends. 
	The top three panels show galaxies with monotonically increasing profiles under the strict criterion(\(\sigma_{\mathrm{tol}}=0\)). The bottom-left panel shows all profiles violating the strict criterion, while the bottom-middle panel shows the mutually exclusive subset of these that also violate the \(1\sigma\) criteria. The bottom-right panel contains five galaxies whose vertical number-density profiles are poorly described by an exponential model.
		\label{f1}}
\end{figure*}

\section{Results and discussion}
\subsection{The overall analysis based on the MW/M31-like galaxies sample}
Among the 60 galaxies, 2 (subhalo IDs 416713 and 490079) contain too few disk star particles to allow an estimate of the scale-height. For the remaining 58 MW/M31-like galaxies, the derived relationships between the radial action, \(J_R\), and the scale-height, \(z_0\), at the present time (i.e., redshift zero) are shown in \cref{f1}, with the corresponding subhalo IDs indicated in the figure legends.
We identify a systematic monotonic increase in scale-height with radial action by verifying that no adjacent \(J_R\) bins exhibit a statistically significant decrease. A downward step is flagged only if
\[
z_{0, i+1} - z_{0, i} < -\,\sigma_{\mathrm{tol}}\,\sqrt{\sigma_i^{2} + \sigma_{i+1}^{2}},
\]
where \(\sigma_i\) is the uncertainty on the scale-height \(z_{0, i}\) and \(\sigma_{\mathrm{tol}}\) is a tolerance parameter. Two choices of \(\sigma_{\mathrm{tol}}\) are used. With \(\sigma_{\mathrm{tol}}=1\) only decreases that exceed the combined \(1\sigma\) uncertainty are flagged. With \(\sigma_{\mathrm{tol}}=0\) the inequality reduces to \(z_{0,i+1}<z_{0,i}\), and any adjacent decrease, however small, is flagged. A profile is declared monotonically increasing under a given \(\sigma_{\mathrm{tol}}\) if the inequality is not satisfied for any adjacent pair.
The six panels of \cref{f1} are organised accordingly. The top three panels show all profiles that are monotonically increasing under the strict criterion, \(\sigma_{\mathrm{tol}}=0\).
The bottom-left panel corresponds to the full sample of profiles violating the strict criterion ($\sigma_{\mathrm{tol}}=0$), characterized by at least one adjacent decrease of any amplitude. Among these, profiles that also violate the $1\sigma$ criterion ($\sigma_{\mathrm{tol}}=1$), where at least one decrease exceeds the combined $1\sigma$ uncertainty, are displayed separately in the bottom-middle panel and are not duplicated in the bottom-left panel. The bottom-middle panel is therefore a subset of the strict-violator sample, and the two panels show mutually exclusive profiles.
There are 5 galaxies whose vertical distributions of disk particles are poorly described by the exponential profile. These outliers are therefore excluded from the above analysis.	
Throughout this paper, we adopt the strict monotonicity criterion (\(\sigma_{\mathrm{tol}}=0\)) to identify a systematic monotonic increase in scale-height with radial action.

A systematic monotonic increase in scale-height with radial action is observed in 31 galaxies, as shown in the top three panels of \cref{f1}, corresponding to 52\% of the 60 MW/M31-like galaxies. This result indicates that the correlation extends well beyond the Milky Way.
Nevertheless, the diverse shapes of this correlation across different galaxies reflect their distinct formation environments and heating histories. 
As major mergers are among the drivers of disk formation and heating, their role in shaping the relationship between radial action and scale-height has not been  explored in cosmological simulations, a gap we address in this work.
The TNG50 simulation, with its diverse population of post-merger galaxies\cite{Sotillo-Ramos2022}, offers a robust foundation for conducting preliminary analyses on this topic.

\begin{figure*}
	\includegraphics[width=\hsize]{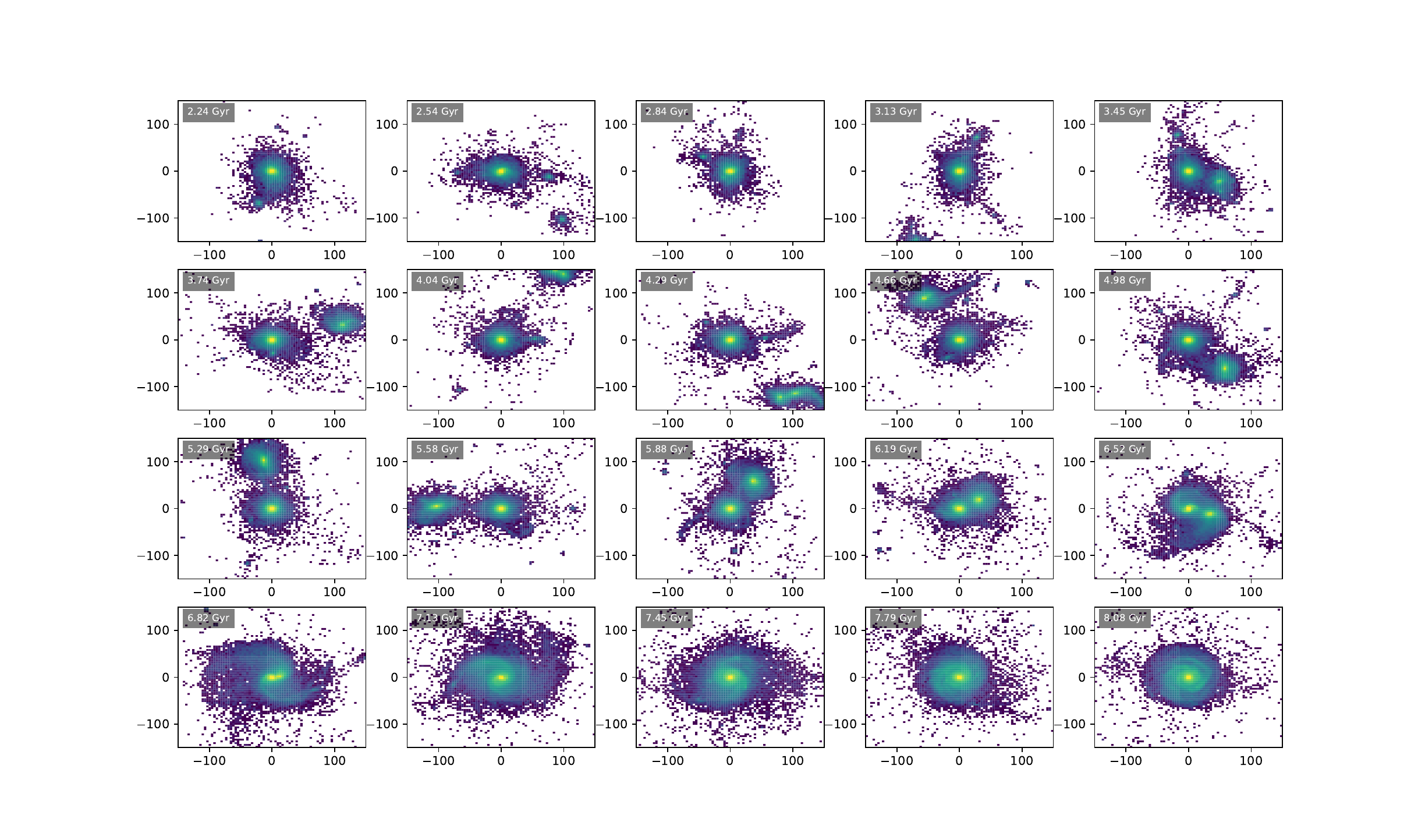}
	\caption{The face-on view of stellar particles for a galaxy with a subfindID of 555601 in the MW/M31-like sample. The cosmic time is shown on the top-left corner of each panel.
		\label{f2}}
\end{figure*}

\subsection{Examining a post-merger galaxy system} 
In this study, we select from the MW/M31-like sample a galaxy with subhalo ID 555601, which experienced a major merger with a mass ratio larger than $1:4$
beginning at 5.88 Gyr and concluding at 7.31 Gyr, and has remained merger-free after the event \cite{Sotillo-Ramos2022}.
The face-on view of the evolution of the stellar particles of this galaxy is illustrated in \cref{f2}. 

\begin{figure}[H]
	\centering
	\includegraphics[width=1.0\columnwidth]{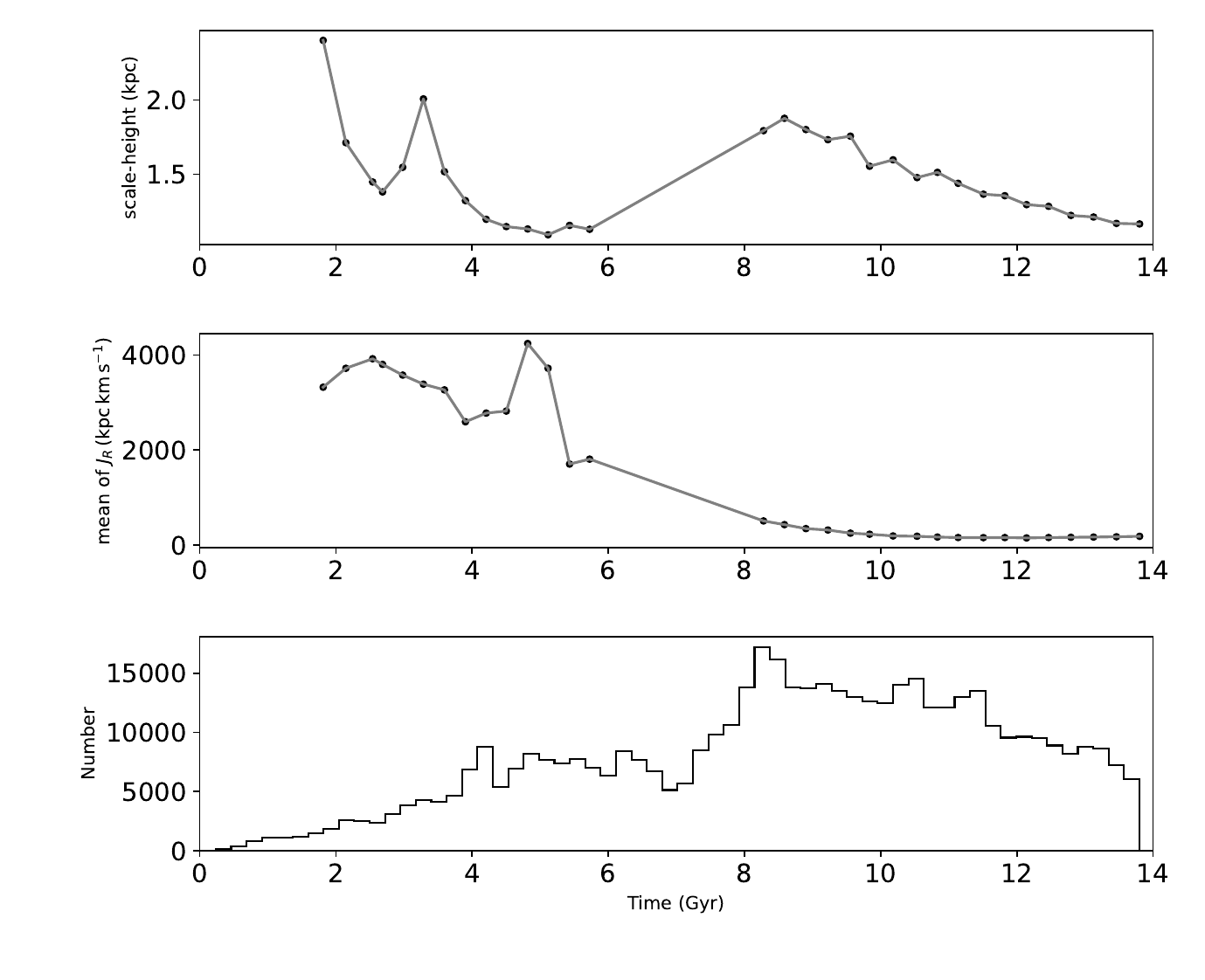}
	\caption{The temporal evolution of the scale-height (top panel) and the mean radial action (middle panel) for the subhalo 555601. Both the scale-height and mean radial action are obtained at each snapshot epochs.
		The bottom panel shows the distribution of formation times of disk star particles, measured at redshift zero.
	} 
	\label{f3} 
\end{figure}

To rapidly evaluate how this major merger influence the radial and vertical extents of the  disk, we present the temporal evolution of the disk scale-height and mean radial action of this galaxy in \cref{f3}. The scale-height and the mean radial action are obtained at each snapshot epochs.
Actions are computed based on the gravitational potential of the galaxy's progenitor. However, no action values are reported for the $\sim$6-8 Gyr interval shown in \cref{f3}, as the gravitational potential perturbations induced by the major merger become dynamically dominant during this period, rendering the progenitor-based potential invalid for deriving reliable dynamical quantities.
Consequently, no scale-height values are estimated either, since isolating disk stars with the \emph{GalaxyChop} package requires a reliable gravitational potential.
We also present the distribution of formation times of disk star particles, measured at redshift zero, in the bottom panel of \cref{f3}.	
Given that the major merger occurred in time interval of 5.88-7.31 Gyr, 
\cref{f3} shows that after the merger concluded, a larger number of disk stars formed and this number generally decreases as the galaxy evolves.
Meanwhile, the disk scale-height rises relative to its value at the onset of the merger and then declines afterward, while the mean radial action of the disk decreases following the merger onset and remains nearly constant at later times.

This specific subhalo was previously analyzed in \cite{Thulasidharan2024}, where the authors investigated its age versus thickness relation. In contrast to their work, the present study leverages this ideal test subhalo. The system experienced exactly one isolated major merger and has remained entirely merger-free in all subsequent evolution. This unique configuration makes it a perfect target to systematically investigate how the major merger affect the relationship between radial action and scale-height.

\begin{figure*}
	\centering
	\includegraphics[width=0.9\linewidth]{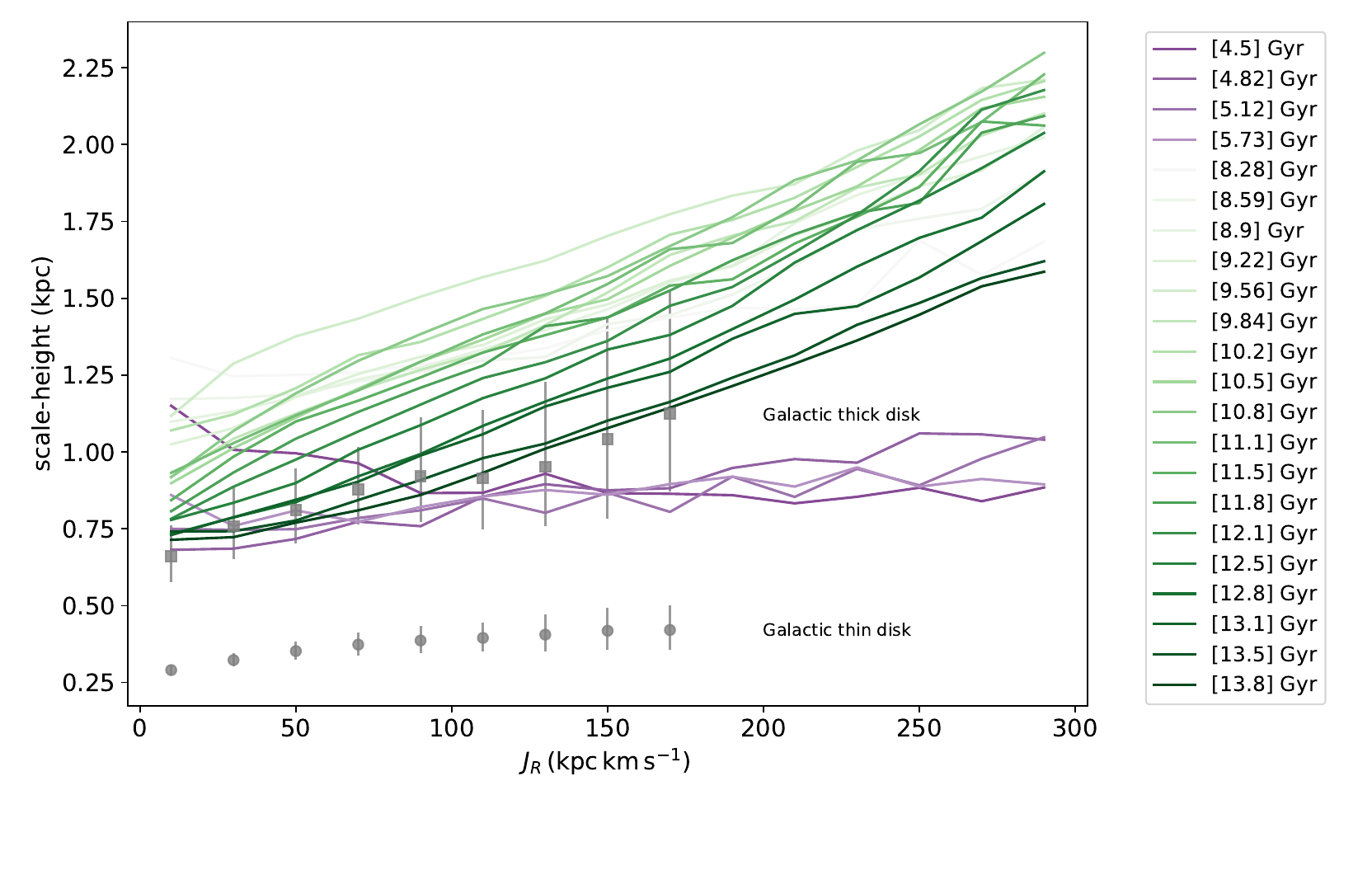}
	\caption{The temporal evolution of the relationship between radial action and scale-height for the subhalo 555601. 
	 The time epochs before and after the major merger concluded are marked by purple and green lines, respectively. 
		The gray squares and circles accompanied by error bars mark the Galactic thick disk and thin disk from the observation results of J23, respectively.
		\label{f4}}
\end{figure*}

To directly quantify the major merger's impact on this radial action versus scale-height relation, we present the evolutionary sequence of this correlation for this galaxy in \cref{f4}.
The time epochs before and after the major merger are marked by purple and green lines, respectively.
For the same reason mentioned before, these relationships at time period of $\sim$6-8 Gyr are not given.
We apply a cutoff of 300 $\rm kpc\, km\, s^{-1}$ to the radial action. 
We exclude results obtained at epochs earlier than 4.5 Gyr because the number of stars available is insufficient to estimate a reliable scale-height. This does not affect our analysis, as we focus on the changes before and after the major merger.

\begin{figure*}
	\centering
	\includegraphics[width=0.8\linewidth]{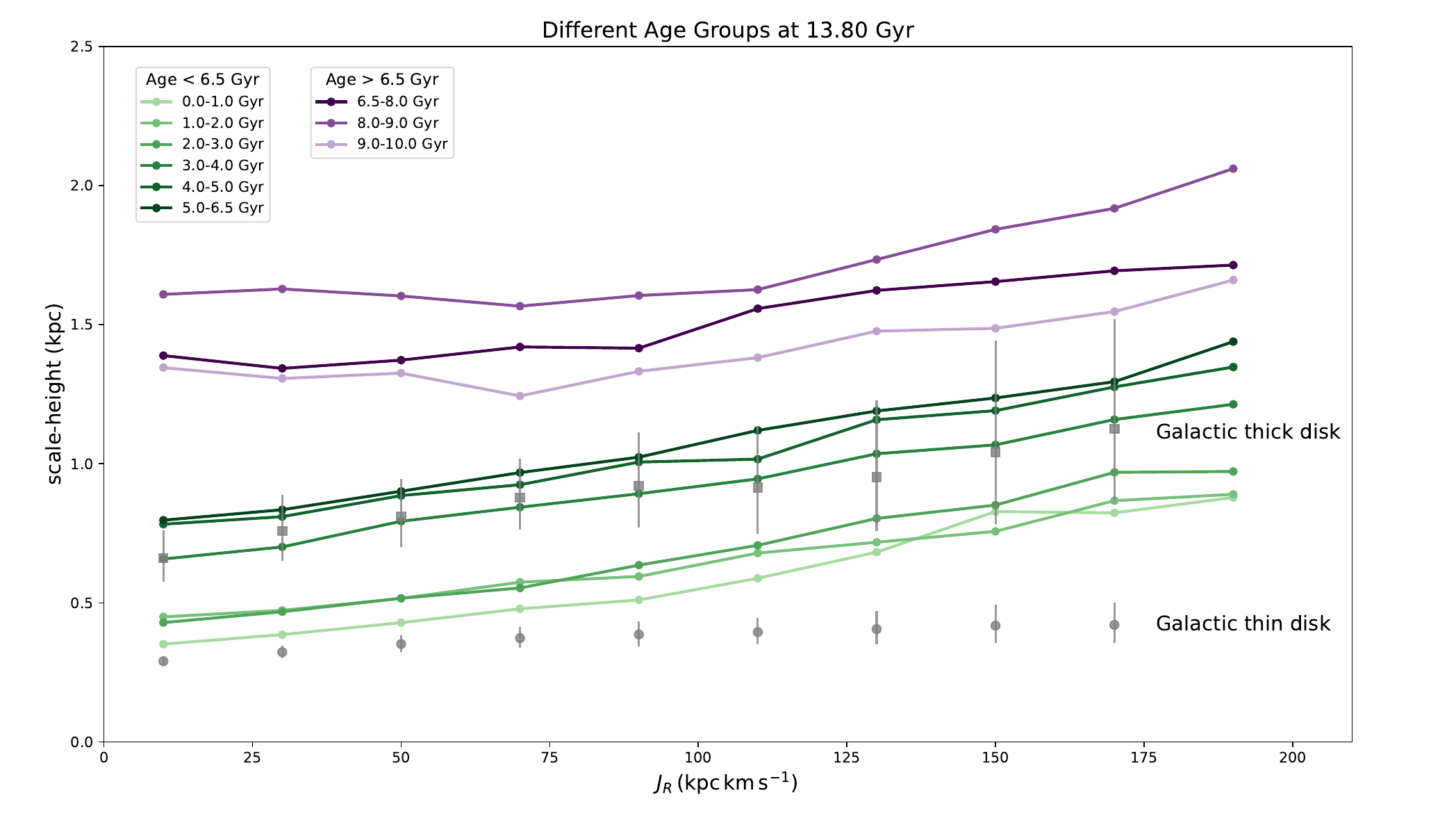}
	\caption{The relationships between radial action and scale-height in different age groups at the present epoch (13.8 Gyr) for subhalo 555601. 
	The major merger happens at cosmic time of [5.8-7.3] Gyr, which corresponds to the age group [6.5-8] Gyr.	 
	Purple and green lines mark the age groups before(or during) and after the major merger, respectively. The gray squares and circles accompanied by error bars mark the Galactic thick disk and thin disk from the observation results of J23, respectively.
		\label{f5}}
\end{figure*}

\cref{f4} shows that before the merger, the scale-height remained roughly constant, with only minor fluctuations with radial action.
After the major merger concluded, a monotonic increase of scale-height with radial action emerged after 8.59 Gyr and continues to the present, with only the 11.5 Gyr snapshot exhibiting a tiny departure from this monotonic trend.
Meanwhile, the scale-height in every radial action bin generally decreases with time.

We additionally include the observational results of the Galactic thin and thick disks from J23\cite{Jia2023} for comparison in \cref{f4}, 
which are represented by gray circles (thin disk)  and gray squares (thick disk) with error bars, respectively.
After the conclusion of the major merger, the relationship between radial action and scale-height converges toward the trend of the Galactic thick disk.
However, the observational data for the MW are obtained at the present epoch. We therefore derive the relations between radial action and scale-height in different age groups at the present epoch (13.8 Gyr) for subhalo 555601, which are presented in \cref{f5}.
Note that the major merger happens at cosmic time of [5.8-7.3] Gyr, which corresponds to the age group [6.5-8] Gyr.	
Purple and green lines mark the age groups before(or during) and after the major merger, respectively. 
The age groups older than 10 Gyr are not shown because the number of disk stars with ages older than 10 Gyr becomes extremely limited when the age interval step is set to 1 Gyr. This small sample size prevents a statistically robust scale-height estimation.
After the major merger ended, a monotonic increase of scale-height with radial action emerges across all post-merger age groups(marked by the green lines).
The only exception is the youngest [0-1] Gyr age group, which shows a slight break in the monotonic increasing trend at the large radial action end. Across these populations, younger groups systematically exhibit smaller scale-heights.
The age groups that formed before the major merger began (shown by the purple lines) do not show a monotonic increase of scale-height with radial action, even though they have experienced a longer dynamical time. These trends are consistent with those shown in \cref{f4}. 

We note a resemblance between the stellar population aged [3-4] Gyr in subhalo 555601 and the Galactic thick disk, as illustrated in  \cref{f5}. These stars formed at cosmic time [9.8-10.8] Gyr, corresponding to [2.5-3.5] Gyr after the major merger concluded at $\sim$7.3 Gyr.
This comparison is limited by mismatched star selection criteria between the simulation and Milky Way observations. We explicitly treat as speculative the idea that the Galactic thick disk's radial action versus scale-height relation could be established $\sim$2.5 Gyr after a major merger, following a timeline analogous to this subhalo. This speculative scenario directly motivates our future work, where we will use controlled isolated galaxy simulations to systematically test Galactic thick disk formation pathways tied to this relation.

\begin{figure*}
	\centering
	\includegraphics[width=\hsize]{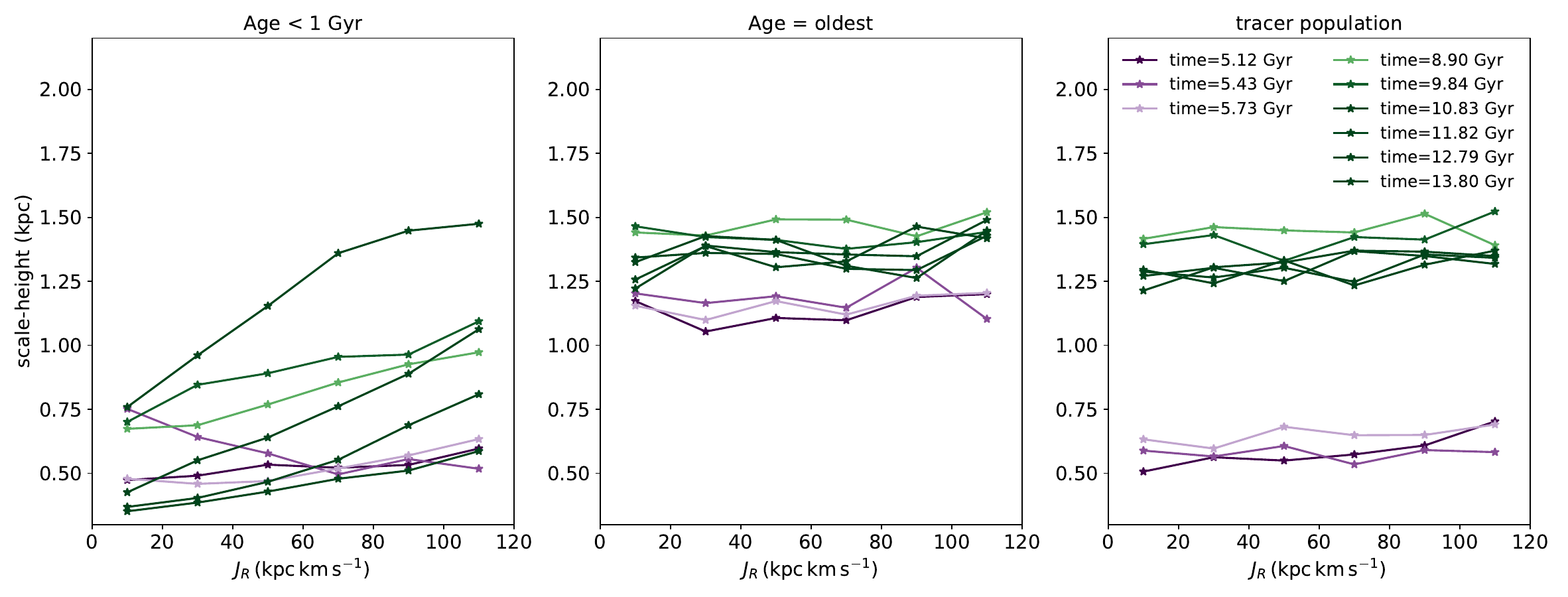}
	\caption{The temporal evolution of the relation between radial action and scale-height for the youngest (left panel), oldest (middle panel), and a tracer (right panel) population. The youngest population is defined as stellar particles with ages less than 1 Gyr. The oldest population consists of particles with ages in the interval $[t_{\rm s}-3,t_{\rm s}]$, where $t_{\rm s}$ denotes the current cosmic time at their corresponding snapshot. These two populations serve as targeted tracers: the youngest star particles track the impact of the major merger-induced star formation on the radial action versus scale-height relation, while the oldest star particles isolate the direct effects of the major merger interactions. 
	The tracer population is selected from stars formed between 4 and 4.5 Gyr, before the major merger begins. In all panels, purple and green lines mark the epochs before and after the major merger, respectively.
		 	\label{f6}}	 
\end{figure*}

To disentangle the respective effects of the major merger-induced dynamical interactions and merger-induced star formation 
on the radial action versus scale-height relationship, 
we plot the temporal evolution of this relation in \cref{f6}, with stellar particles younger than 1 Gyr shown in the left panel and the oldest stellar particles presented in the middle panel. We note that to ensure a sufficient number of star particles for robust scale-height estimation, particularly for the oldest stellar populations, we impose a uniform radial action cutoff at 120 $\rm kpc\, km\, s^{-1}$ for all populations in \cref{f6}. This choice differs from the radial action cutoff adopted in \cref{f5}.
Stellar particles younger than 1 Gyr act as a proxy for recently formed stars, tracing the imprint of the major merger-induced star formation activity. 
The oldest stellar particles are defined as those whose ages fall within $[t_{\rm s}-3,t_{\rm s}]$, where $t_{\rm s}$ denotes the current cosmic time of the corresponding snapshot, and this population is used to trace the dynamical influence of the major merger interactions. We adopt this relatively broad age range to ensure that the scale-height estimation contains a sufficient number of particles to yield a statistically robust measurement.  For clarity, multiple epochs  
before and after the major merger are plotted in \cref{f6}, marked by purple and green lines respectively. 

A prominent feature in the left panel of \cref{f6} is that a monotonic increase of scale-height with radial action emerges after the major merger concludes. 
This trend persists through the full post-merger evolution all the way to the present day at 13.8 Gyr cosmic time. 
This trend, observed exclusively in the post-merger evolution of this specific subhalo, is qualitatively consistent with the scenario that merger-induced star formation contributes to the development of such a monotonic relation in this specific subhalo.
Several Gyr after the major merger has completed, the subsequent in-situ star formation during the secular evolution of the galaxy may also help sustain this monotonic correlation. 
We explicitly note that this result is derived from a single subhalo, and its generality to other galaxies remains to be verified with a larger simulation sample and control isolated galaxy set. 
We further caution that the radial action is potential-dependent and coordinate-system-dependent across snapshots, and the gravitational potential changes significantly across the major merger. Therefore, any change in the relation between scale-height and radial action across the merger cannot be uniquely attributed to merger-induced effects; it may fully or partly arise from changes in the potential and coordinate system. Nevertheless, because the potential evolves slowly during the post-merger secular phase, radial action can be regarded as approximately conserved there. This makes the inference that subsequent in-situ star formation during secular evolution may help sustain the monotonic relation more internally consistent. Even so, we emphasize that this does not establish a definitive causal link to merger-induced star formation; it merely indicates that such a scenario remains plausible for this system and warrants further dedicated investigation.

The monotonic correlation between radial action and scale-height in the left panel of \cref{f6} stands in sharp contrast to the middle panel, where no such monotonic relation emerges at any epoch across the full post-merger evolution to the present day. This contrasting behavior is further confirmed by the tracer population formed between 4 and 4.5 Gyr, which also never develops a monotonic relation across the entire post-merger phase up to the present day. 
This feature highlights a clear empirical difference between the youngest and oldest stellar populations in this specific subhalo. 
However, the present analysis does not allow us to attribute the absence of a monotonic trend in the post-merger phase to the major merger. The relation can also be affected by the adopted coordinate system, by potential-modeling systematics, and by processes other than the major merger. We therefore limit our interpretation to this empirical difference and do not draw a definitive causal link between merger-induced dynamical heating and the absence of a monotonic trend.

The plausible scenario inferred above, namely that star formation after the major merger concludes can establish a monotonic increase of scale-height with radial action, highlights the role of post-major-merger star formation in setting the final structural properties of the disk for this subhalo.
This is somewhat consistent with the arguments of \cite{Thulasidharan2024}, who investigated the age versus thickness relation of the same subhalo and attributed the pattern to merger-driven perturbation of the gaseous disk, which first produces stars with larger birth thickness and later forms a thinner, colder disk after gas settling.

\section{Summary and conclusions}
In this work, we investigate the relationship between radial action and scale-height for 60 arbitrarily selected galaxies from MW/M31-like catalogue with 
a total of 198 galaxies. The scale-heights are estimated in radial action bins
at redshift is zero to obtain the relationship between radial action and scale-height. 
We find that 31 galaxies in our sample show a monotonic increase of scale-height with radial action, corresponding to 52$\%$ of the total selected sample. This monotonic trend has been reported for the Galactic thin and thick disks by\cite{Jia2023}. Our result reveals that this characteristic correlation is not a unique feature of the Milky Way, and extends to the broader population of MW/M31-like galaxies.
 
We conducted a detailed study of a galaxy (subhalo ID 555601) from the MW/M31 sample to investigate how major mergers shape the relationship between radial action and scale-height. This galaxy experienced a major merger, defined as having a stellar mass ratio greater than 1:4, which began at 5.88 Gyr and concluded at 7.31 Gyr \cite{Sotillo-Ramos2022}. It has remained free of further mergers since then, making it an ideal test case for understanding how a major merger shapes the radial action versus scale-height relation.
The main results are summarized as follows:
\begin{itemize}
	\item  Before the merger, no monotonic increase of scale-height with radial action is observed. However, after the major merger concluded, a monotonic increase of scale-height with radial action emerges and persists as the galaxy evolves, whereas the scale-height in each radial action bin generally decreases.
	
	\item By tracing the evolution of the radial action versus scale-height relation for both a population formed before the major merger began and the oldest stellar population, we find that no monotonic increase of scale-height with radial action is present either before or after the major merger.
	
	\item By tracing the evolution of the radial action versus scale-height relation for the youngest stellar population, we find that no monotonic increase of scale-height with radial action is present before the merger began, whereas such an increase emerges after the major merger concluded. This may indicate, but does not uniquely require, that major merger-induced star formation establishes this monotonic trend in this specific subhalo. This trend is further sustained by subsequent in-situ star formation during the galaxy's secular evolution, even several Gyr after the major merger has fully ended.
	
	\item Comparing the radial action versus scale-height relations for different age groups of this galaxy at redshift zero, we find that no monotonic increase of scale-height with radial action is present for age groups formed before the major merger began, whereas age groups formed after the major merger concluded do exhibit such an increase. In addition, the age group that formed [2.5-3.5] Gyr after the major merger concluded matches that of the Galactic thick disk.
		
\end{itemize}

Since the age of the Galactic thick disk exceeds the age range of the matched star particle population in subhalo 555601, the Galactic thick disk has undergone additional dynamical processes that are not represented in our current simulation sample. Given that our knowledge of how these unaccounted processes shape the radial action versus scale-height relation remains incomplete, any attempt to interpret the close match between the radial action versus scale-height relation of the stellar population formed [2.5-3.5] Gyr after the major merger concluded and the observed relation in the Galactic thick disk may be misinterpreted or overinterpreted. Furthermore, the present analysis is based on a single case study. Some derived properties may exhibit galaxy-to-galaxy variation and should not be assumed to hold universally across all merger histories. Even with these caveats, the present work successfully identifies a trend in the Galactic thick disk that is well worth further study. We will extend this work to a larger sample of well-controlled simulations in follow-up studies. This approach therefore provides a new observationally accessible path to help constrain the formation history of the Galactic thick disk.

\Acknowledgements{This work was supported by the Scientific Research Startup Foundation of Shangqiu Normal University(No. 700155), the Natural Science Foundation of Henan Province(Project No. 252300420345), the National Natural Science Foundation of China under grant No. 12588202, the National Key R$\&$D Program of China under grant No. 2024YFA1611900, and the Strategic Priority Research Program of Chinese Academy of Science under grant No. XDB1160102.
C.Y. acknowledge the support from the National Natural Science Foundation of China under grant No. 12403025. Y.Q. Chen acknowledge the support from the National Natural Science Foundation of China under grant Nos. 12373020.}

\InterestConflict{The authors declare that they have no conflict of interest.}


\bibliographystyle{scpma} 
\bibliography{ref} 

\begin{thebibliography}{10}
\providecommand{\url}[1]{\texttt{#1}}
\providecommand{\urlprefix}{URL }
\providecommand{\doi}[1]{doi:~\href{http://doi.org/#1}{\nolinkurl{#1}}}
\providecommand{\arXiv}[1]{\href{https://arxiv.org/abs/#1}{\nolinkurl{https://arxiv.org/abs/#1}}}
\providecommand{\eprint}[1]{\href{http://arxiv.org/abs/#1}{\nolinkurl{#1}}}

\bibitem{Gilmore1983}
G.~{Gilmore} and N.~{Reid}, MNRAS \textbf{202}, 1025 (1983).

\bibitem{Du2006}
C.~{Du}, J.~{Ma}, Z.~{Wu}, and X.~{Zhou}, MNRAS \textbf{372}, 1304 (2006),
  arXiv: \eprint{astro-ph/0608712}.

\bibitem{Juric2008}
M.~{Juri{\'c}}, {\v Z}.~{Ivezi{\'c}}, A.~{Brooks}, R.~H. {Lupton},
  D.~{Schlegel}, D.~{Finkbeiner}, N.~{Padmanabhan}, N.~{Bond}, B.~{Sesar},
  C.~M. {Rockosi}, G.~R. {Knapp}, J.~E. {Gunn}, T.~{Sumi}, D.~P. {Schneider},
  J.~C. {Barentine}, H.~J. {Brewington}, J.~{Brinkmann}, M.~{Fukugita},
  M.~{Harvanek}, S.~J. {Kleinman}, J.~{Krzesinski}, D.~{Long}, E.~H. {Neilsen},
  Jr., A.~{Nitta}, S.~A. {Snedden}, and D.~G. {York}, ApJ \textbf{673}, 864
  (2008), arXiv: \eprint{astro-ph/0510520}.

\bibitem{Jia2014}
Y.~{Jia}, C.~{Du}, Z.~{Wu}, X.~{Peng}, J.~{Ma}, X.~{Zhou}, X.~{Fan}, Z.~{Fan},
  Y.~{Jing}, Z.~{Jiang}, M.~{Lesser}, J.~{Nie}, E.~{Olszewski}, S.~{Shen},
  J.~{Wang}, H.~{Zou}, T.~{Zhang}, and Z.~{Zhou}, MNRAS \textbf{441}, 503
  (2014), arXiv: \eprint{1403.3490}.

\bibitem{Mackereth2017}
J.~T. {Mackereth}, J.~{Bovy}, R.~P. {Schiavon}, G.~{Zasowski}, K.~{Cunha},
  P.~M. {Frinchaboy}, A.~E. {Garc{\'{\i}}a Perez}, M.~R. {Hayden},
  J.~{Holtzman}, S.~R. {Majewski}, S.~{M{\'e}sz{\'a}ros}, D.~L. {Nidever},
  M.~{Pinsonneault}, and M.~D. {Shetrone}, MNRAS \textbf{471}, 3057 (2017),
  arXiv: \eprint{1706.00018}.

\bibitem{Spitzer1942}
L.~{Spitzer}, Jr., \apj \textbf{95}, 329 (1942).

\bibitem{Xiang2018}
M.~{Xiang}, J.~{Shi}, X.~{Liu}, H.~{Yuan}, B.~{Chen}, Y.~{Huang}, C.~{Wang},
  Y.~{Wu}, Z.~{Tian}, Z.~{Huo}, H.~{Zhang}, and M.~{Zhang}, \apjs \textbf{237},
  33 (2018), arXiv: \eprint{1807.04592}.

\bibitem{Vieira2023}
K.~Vieira, V.~Korchagin, G.~Carraro, and A.~Lutsenko, Galaxies \textbf{11}
  (2023), \urlprefix\url{https://www.mdpi.com/2075-4434/11/3/77}.

\bibitem{Brook2004}
C.~B. {Brook}, D.~{Kawata}, B.~K. {Gibson}, and K.~C. {Freeman}, ApJ
  \textbf{612}, 894 (2004), arXiv: \eprint{astro-ph/0405306}.

\bibitem{Bournaud2009}
F.~{Bournaud}, B.~G. {Elmegreen}, and M.~{Martig}, ApJ \textbf{707}, L1 (2009),
  arXiv: \eprint{0910.3677}.

\bibitem{Grand2016}
R.~J.~J. {Grand}, V.~{Springel}, F.~A. {G{\'o}mez}, F.~{Marinacci},
  R.~{Pakmor}, D.~J.~R. {Campbell}, and A.~{Jenkins}, \mnras \textbf{459}, 199
  (2016), arXiv: \eprint{1512.02219}.

\bibitem{Spitzer1953}
J.~{Spitzer}, Lyman and M.~{Schwarzschild}, \apj \textbf{118}, 106 (1953).

\bibitem{Lacey1984}
C.~G. {Lacey}, \mnras \textbf{208}, 687 (1984).

\bibitem{Hanninen2002}
J.~{H{\"a}nninen} and C.~{Flynn}, \mnras \textbf{337}, 731 (2002), arXiv:
  \eprint{astro-ph/0208426}.

\bibitem{Saha2010}
K.~{Saha}, Y.-H. {Tseng}, and R.~E. {Taam}, \apj \textbf{721}, 1878 (2010),
  arXiv: \eprint{1008.0787}.

\bibitem{Barbanis1967}
B.~{Barbanis} and L.~{Woltjer}, \apj \textbf{150}, 461 (1967).

\bibitem{Lynden-Bell1972}
D.~{Lynden-Bell} and A.~J. {Kalnajs}, \mnras \textbf{157}, 1 (1972).

\bibitem{Carlberg1985}
R.~G. {Carlberg} and J.~A. {Sellwood}, \apj \textbf{292}, 79 (1985).

\bibitem{Toth1992}
G.~{Toth} and J.~P. {Ostriker}, \apj \textbf{389}, 5 (1992).

\bibitem{Abadi2003}
M.~G. {Abadi}, J.~F. {Navarro}, M.~{Steinmetz}, and V.~R. {Eke}, ApJ
  \textbf{597}, 21 (2003), arXiv: \eprint{astro-ph/0212282}.

\bibitem{Quinn1993}
P.~J. {Quinn}, L.~{Hernquist}, and D.~P. {Fullagar}, ApJ \textbf{403}, 74
  (1993).

\bibitem{House2011}
E.~L. {House}, C.~B. {Brook}, B.~K. {Gibson}, P.~{S{\'a}nchez-Bl{\'a}zquez},
  S.~{Courty}, C.~G. {Few}, F.~{Governato}, D.~{Kawata}, R.~{Ro{\v{s}}kar},
  M.~{Steinmetz}, G.~S. {Stinson}, and R.~{Teyssier}, \mnras \textbf{415}, 2652
  (2011), arXiv: \eprint{1104.2037}.

\bibitem{Soderblom2010}
D.~R. {Soderblom}, ARA\&A \textbf{48}, 581 (2010), arXiv: \eprint{1003.6074}.

\bibitem{Ting2019}
Y.-S. {Ting} and H.-W. {Rix}, \apj \textbf{878}, 21 (2019), arXiv:
  \eprint{1808.03278}.

\bibitem{Jia2023}
Y.~{Jia}, Y.~{Chen}, C.~{Du}, and G.~{Zhao}, \aap \textbf{669}, A107 (2023),
  arXiv: \eprint{2212.08519}.

\bibitem{Jia2024}
Y.~{Jia}, C.~{Yang}, Y.~{Chen}, C.~{Du}, and G.~{Zhao}, \aap \textbf{692}, A167
  (2024), arXiv: \eprint{2411.12432}.

\bibitem{Palicio2025}
P.~A. {Palicio}, A.~{Recio-Blanco}, T.~{Tepper-Garc{\'\i}a}, E.~{Poggio},
  S.~{Peirani}, Y.~{Dubois}, P.~J. {McMillan}, J.~{Bland-Hawthorn},
  K.~{Kraljic}, and M.~{Barbillon}, \aap \textbf{695}, A193 (2025), arXiv:
  \eprint{2412.17515}.

\bibitem{Belokurov2018}
V.~{Belokurov}, D.~{Erkal}, N.~W. {Evans}, S.~E. {Koposov}, and A.~J. {Deason},
  \mnras \textbf{478}, 611 (2018), arXiv: \eprint{1802.03414}.

\bibitem{Myeong2018}
G.~C. {Myeong}, N.~W. {Evans}, V.~{Belokurov}, J.~L. {Sanders}, and S.~E.
  {Koposov}, \apjl \textbf{856}, L26 (2018), arXiv: \eprint{1802.03351}.

\bibitem{Helmi18}
A.~{Helmi}, C.~{Babusiaux}, H.~H. {Koppelman}, D.~{Massari}, J.~{Veljanoski},
  and A.~G.~A. {Brown}, \nat \textbf{563}, 85 (2018), arXiv:
  \eprint{1806.06038}.

\bibitem{Haywood2018}
M.~{Haywood}, P.~{Di Matteo}, M.~D. {Lehnert}, O.~{Snaith}, S.~{Khoperskov},
  and A.~{G{\'o}mez}, \apj \textbf{863}, 113 (2018), arXiv:
  \eprint{1805.02617}.

\bibitem{Zhao21}
G.~{Zhao} and Y.~{Chen}, Science China Physics, Mechanics, and Astronomy
  \textbf{64}, 239562 (2021), arXiv: \eprint{2012.01282}.

\bibitem{Pillepich2019}
A.~{Pillepich}, D.~{Nelson}, V.~{Springel}, R.~{Pakmor}, P.~{Torrey},
  R.~{Weinberger}, M.~{Vogelsberger}, F.~{Marinacci}, S.~{Genel}, A.~{van der
  Wel}, and L.~{Hernquist}, \mnras \textbf{490}, 3196 (2019), arXiv:
  \eprint{1902.05553}.

\bibitem{Nelson2019}
D.~{Nelson}, A.~{Pillepich}, V.~{Springel}, R.~{Pakmor}, R.~{Weinberger},
  S.~{Genel}, P.~{Torrey}, M.~{Vogelsberger}, F.~{Marinacci}, and
  L.~{Hernquist}, \mnras \textbf{490}, 3234 (2019), arXiv: \eprint{1902.05554}.

\bibitem{Pillepich2024}
A.~{Pillepich}, D.~{Sotillo-Ramos}, R.~{Ramesh}, D.~{Nelson}, C.~{Engler},
  V.~{Rodriguez-Gomez}, M.~{Fournier}, M.~{Donnari}, V.~{Springel}, and
  L.~{Hernquist}, \mnras \textbf{535}, 1721 (2024), arXiv: \eprint{2303.16217}.

\bibitem{Nelson2018}
D.~{Nelson}, A.~{Pillepich}, V.~{Springel}, R.~{Weinberger}, L.~{Hernquist},
  R.~{Pakmor}, S.~{Genel}, P.~{Torrey}, M.~{Vogelsberger}, G.~{Kauffmann},
  F.~{Marinacci}, and J.~{Naiman}, \mnras \textbf{475}, 624 (2018), arXiv:
  \eprint{1707.03395}.

\bibitem{Naiman2018}
J.~P. {Naiman}, A.~{Pillepich}, V.~{Springel}, E.~{Ramirez-Ruiz}, P.~{Torrey},
  M.~{Vogelsberger}, R.~{Pakmor}, D.~{Nelson}, F.~{Marinacci}, L.~{Hernquist},
  R.~{Weinberger}, and S.~{Genel}, \mnras \textbf{477}, 1206 (2018), arXiv:
  \eprint{1707.03401}.

\bibitem{Pillepich2018}
A.~{Pillepich}, D.~{Nelson}, L.~{Hernquist}, V.~{Springel}, R.~{Pakmor},
  P.~{Torrey}, R.~{Weinberger}, S.~{Genel}, J.~P. {Naiman}, F.~{Marinacci}, and
  M.~{Vogelsberger}, \mnras \textbf{475}, 648 (2018), arXiv:
  \eprint{1707.03406}.

\bibitem{Marinacci2018}
F.~{Marinacci}, M.~{Vogelsberger}, R.~{Pakmor}, P.~{Torrey}, V.~{Springel},
  L.~{Hernquist}, D.~{Nelson}, R.~{Weinberger}, A.~{Pillepich}, J.~{Naiman},
  and S.~{Genel}, \mnras \textbf{480}, 5113 (2018), arXiv: \eprint{1707.03396}.

\bibitem{Springel2018}
V.~{Springel}, R.~{Pakmor}, A.~{Pillepich}, R.~{Weinberger}, D.~{Nelson},
  L.~{Hernquist}, M.~{Vogelsberger}, S.~{Genel}, P.~{Torrey}, F.~{Marinacci},
  and J.~{Naiman}, \mnras \textbf{475}, 676 (2018), arXiv: \eprint{1707.03397}.

\bibitem{Springel2001}
V.~{Springel}, S.~D.~M. {White}, G.~{Tormen}, and G.~{Kauffmann}, \mnras
  \textbf{328}, 726 (2001), arXiv: \eprint{astro-ph/0012055}.

\bibitem{Rodriguez-Gomez2015}
V.~{Rodriguez-Gomez}, S.~{Genel}, M.~{Vogelsberger}, D.~{Sijacki},
  A.~{Pillepich}, L.~V. {Sales}, P.~{Torrey}, G.~{Snyder}, D.~{Nelson},
  V.~{Springel}, C.-P. {Ma}, and L.~{Hernquist}, \mnras \textbf{449}, 49
  (2015), arXiv: \eprint{1502.01339}.

\bibitem{Sotillo-Ramos2022}
D.~{Sotillo-Ramos}, A.~{Pillepich}, M.~{Donnari}, D.~{Nelson}, L.~{Eisert},
  V.~{Rodriguez-Gomez}, G.~{Joshi}, M.~{Vogelsberger}, and L.~{Hernquist},
  \mnras \textbf{516}, 5404 (2022), arXiv: \eprint{2211.00036}.

\bibitem{Cristiani2024}
V.~A. {Cristiani}, M.~G. {Abadi}, A.~{Taverna}, J.~{Cabral}, F.~{Benelli}, and
  B.~{S{\'a}nchez}, \aap \textbf{692}, A63 (2024), arXiv: \eprint{2410.00105}.

\bibitem{Vasiliev2019AGAMA}
E.~{Vasiliev}, \mnras \textbf{482}, 1525 (2019), arXiv: \eprint{1802.08239}.

\bibitem{Bienayme1987}
O.~{Bienayme}, A.~C. {Robin}, and M.~{Creze}, A\&A \textbf{180}, 94 (1987).

\bibitem{Thulasidharan2024}
L.~{Thulasidharan}, E.~{D'Onghia}, R.~{Benjamin}, R.~{Drimmel}, E.~{Poggio},
  and A.~{Queiroz}, arXiv e-prints arXiv:2412.12304 (2024), arXiv:
  \eprint{2412.12304}.

\end{thebibliography}


\end{multicols}
\end{document}